\documentclass[11pt]{article}
\usepackage[T1]{fontenc}
\usepackage[utf8]{inputenc}
\usepackage[margin=1in]{geometry}
\usepackage{amsmath,amssymb,amsthm}
\usepackage{booktabs}
\usepackage{graphicx}
\usepackage{xcolor}
\usepackage{authblk}
\usepackage{fancyhdr}
\usepackage{xurl}
\usepackage[backend=biber,style=numeric,sorting=none,giveninits=true,
maxbibnames=6,minbibnames=3,uniquelist=false,doi=true,eprint=true]{biblatex}
\usepackage[colorlinks=true,linkcolor=blue,citecolor=blue,urlcolor=blue]{hyperref}
\newtheorem{proposition}{Proposition}
\newtheorem{corollary}{Corollary}
\newcommand{\nq}{n_q}
\newcommand{\CX}{\mathrm{CX}}

\newcommand{\Rz}{\mathrm{Rz}}

\newcommand{\ev}[1]{\textsf{#1}}

\title{Quantum Simulation of Nonlinear Klein--Gordon Dynamics:
Digitization Systematics and Qubit-Register Circuits}
\author[a,b,c]{Thitiwuth Chaiyatho}
\author[a]{Wiwittawin Sukmas\thanks{Corresponding author: \href{mailto:Wiwittawin.S@chula.ac.th}{Wiwittawin.S@chula.ac.th}}}
\author[b,c]{Xiao-Ye Xu}
\author[b,c]{Jin-Shi Xu}

\affil[a]{Extreme Condition Physics Research Laboratory and Center of Excellence
in Physics of Energy Materials (CE:PEM), Department of Physics, Faculty of Science,
Chulalongkorn University, Bangkok 10330, Thailand}
\affil[b]{Laboratory of Quantum Information, University of Science and
Technology of China, Hefei, Anhui 230026, China}
\affil[c]{Anhui Province Key Laboratory of Quantum Network, University of
Science and Technology of China, Hefei, Anhui 230026, China}
\date{21 December 2026}

\begin{document}
\maketitle

\noindent\textbf{Research Article}

\begin{abstract}
An error-resolved framework is presented for quantum simulation of nonlinear Klein--Gordon dynamics on position-grid qubit registers, separating field digitization, state preparation, propagator synthesis, and noise. An exact momentum-space tight-binding formulation and wrapped-Gaussian asymptotics distinguish field-range from momentum-window errors. The predicted gap-shift decay exponent, $0.08839$, agrees with the fitted value $0.08824$. The maximum theory--exact-diagonalization residual is $4.5\times10^{-5}$ of the shift. State-support diagnostics show that coarse registers can appear artificially efficient in adiabatic preparation because their target states are less distorted. Closed-form Walsh gate counts, polynomial Walsh support of the $\phi^4$ kick, and parallel on-site scheduling provide an exact circuit-synthesis baseline. Held-out benchmarks for a splitting variational quantum algorithm (splitting-sVQA) identify an observed crossover near a $55\%$ nonlinear-kick error share. Its depth ratio relative to Yoshida propagation is $2.85$--$2.91$ across the scan. At the finest tested Duffing register, Trotter refinement increases worst-time fidelity from $0.6985$ to $0.9026$. Sampled and density-matrix responses further reveal wrong-sign linear zero-noise extrapolation after the folded observable crosses zero. The framework connects analytic error control, auditable circuit accounting, and independent validation for qubit-based scalar-field simulation. All results are exact classical calculations or classical circuit simulations, not hardware measurements or evidence of quantum advantage.
\end{abstract}


\section{Introduction and positioning}
\label{sec:intro}

Real-time interacting field dynamics motivates quantum simulation because classical methods face complementary obstructions. Monte Carlo path integrals encounter a sign problem, tensor networks are limited by entanglement growth, and exact diagonalization scales exponentially with the number of lattice sites. These limitations motivate Feynman's simulator proposal and its later development~\cite{feynman2018simulating,georgescu2014quantum,preskill2018quantum}. The practical implication is that an encoding must be assessed together with its propagation and noise errors, rather than by qubit count alone.

Nonperturbative targets include false-vacuum decay and bubble-wall collisions, which have been studied in spin-chain settings~\cite{milsted2022collisions}. Lattice-gauge-theory roadmaps likewise emphasize real-time dynamics~\cite{banuls2020simulating}. For scalar fields, the missing ingredient is a quantitative account of the error introduced by the register itself. That account must be connected to explicit circuit costs before device requirements can be interpreted.

We use the encoding family introduced by Jordan, Lee, and Preskill (JLP)~\cite{JLP2014,JLP2012,JKLP2018}. Each lattice site stores a binary field digitization on $\nq$ qubits. Three error layers then arise: field digitization, approximate propagation, and hardware or model noise. They are logically distinct, and a small error in one layer cannot compensate an uncontrolled error in another.

Spatial discretization and finite spatial volume are familiar lattice systematics with analytic finite-size theory~\cite{Luscher1986I,Luscher1986II}. Field digitization is instead specific to the quantum encoding. Sampling-theorem scaling has been established by Klco and Savage~\cite{KlcoSavage2019,KlcoSavage2020}, while harmonic-oscillator truncations underlie the electron-phonon simulations of Macridin \emph{et al.}~\cite{Macridin2018PRL,Macridin2018PRA}. Continuous-variable qumodes provide a complementary route~\cite{Rainaldi2026}, and small-register demonstrations make the truncation question immediate~\cite{Kapil2018,Zemlevskiy2025}. The implication is a need for observable-level digitization errors at fixed encoding, not scaling estimates alone.

\paragraph*{Contributions.}
(i)~An exact tight-binding reformulation and wrapped-Gaussian asymptotics separate the two digitization channels controlling the on-site gap (Sec.~\ref{sec:range}).
(ii)~A state-dependent operating window and an adiabatic-preparation warning show how register choice changes both dynamics and its target state (Secs.~\ref{sec:range} and~\ref{sec:prep}).
(iii)~Closed-form gate accounting covers the known Walsh construction, the polynomial support of the $\phi^4$ kick, and parallel on-site scheduling (Sec.~\ref{sec:gates}).
(iv)~Circuit and noise case studies establish a conditional sVQA crossover, a scoped linear-ZNE obstruction, and convergence diagnostics for the least-converged benchmarks (Sec.~\ref{sec:frontier}).
The resource estimates of Sec.~\ref{sec:hardware} then connect these results to circuit scaling and model-dependent depth implications.

\begin{figure}[t]
\centering
\includegraphics[width=0.98\textwidth]{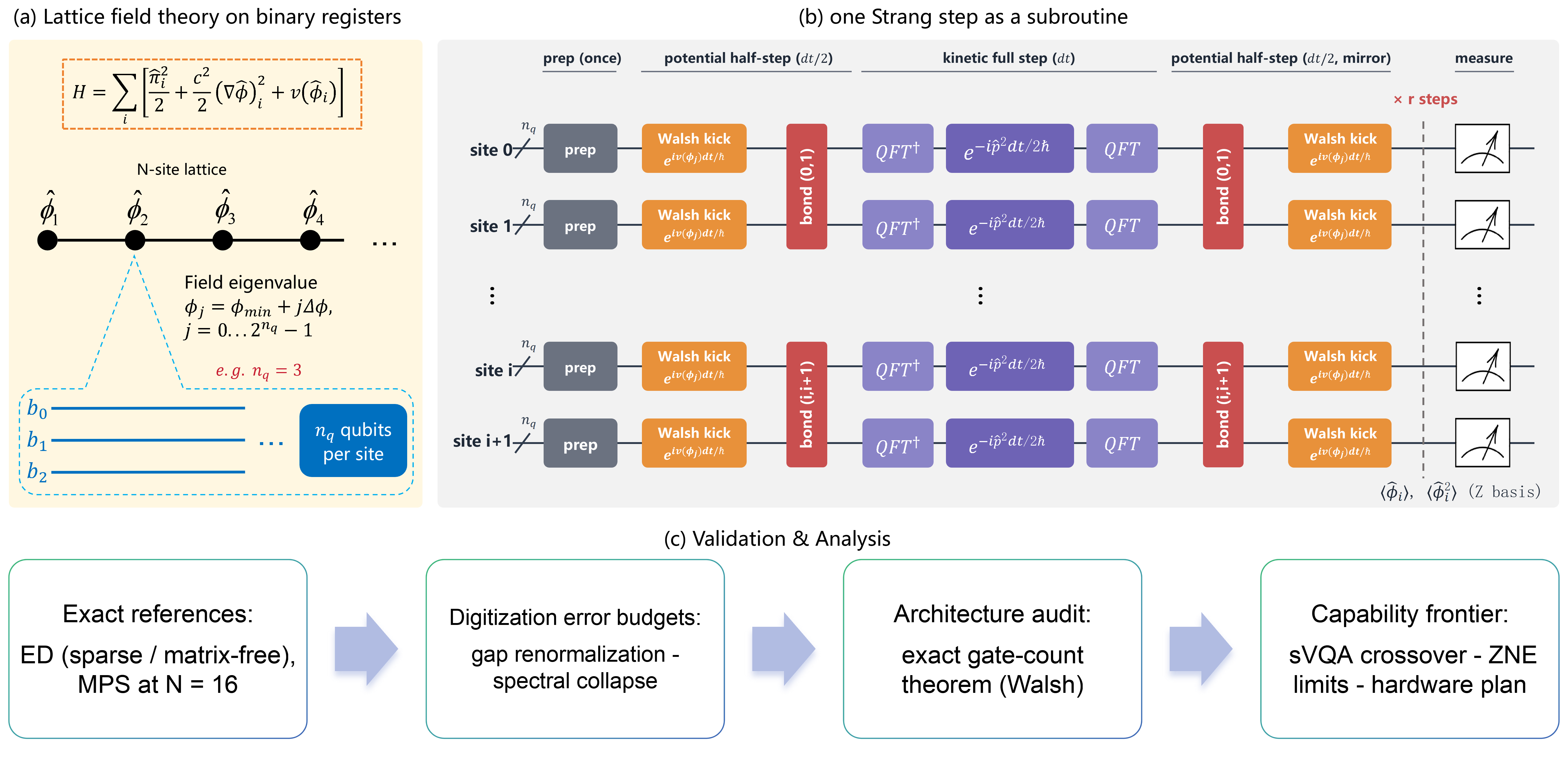}
\caption{\label{fig:workflow}
The pipeline separates digitization, propagator, and noise errors. (a)~Position-grid encoding of the lattice Hamiltonian. (b)~A Strang-step circuit and its diagonal nonlinear kicks. (c)~Classical references and diagnostics assigned to each error layer. Supporting Information, Section~S3 gives rendered circuit subroutines.}
\end{figure}

Figure~\ref{fig:workflow} summarizes the error taxonomy and the production pipeline. Each claim below is assigned to the layer whose error it measures.

\paragraph*{Evidence tiers.}
Quantitative statements use \ev{noiseless-sim} for exact-amplitude circuit simulation, \ev{noisy-sim} for sampled or density-matrix calculations with an explicit noise model, and \ev{exact} for classical diagonalization or analytic theory. No device data are used. Classical training times and wall-clock measurements are identified as implementation costs, not quantum-performance claims.

\section{Digitization error budgets}
\label{sec:budgets}

We study the lattice Klein--Gordon Hamiltonian on $N$ sites,
\begin{equation}
H=\sum_{i=1}^{N}\Big[\tfrac{1}{2}\hat\pi_i^2
+\tfrac{c^2}{2}(\nabla\hat\phi)_i^2
+v(\hat\phi_i)\Big],
\label{eq:H}
\end{equation}
with boundary conditions stated for each benchmark. The potential is either the massive $\phi^4$ form
\begin{equation}
v(\phi)=\tfrac{\mu^2}{2}\phi^2+\tfrac{\lambda}{4}\phi^4
\end{equation}
or the sine-Gordon form. In the position-grid encoding, $\hat\phi_i$ multiplies $d=2^{\nq}$ field eigenvalues $\phi_j=\phi_{\min}+j\Delta\phi$. Its conjugate momentum is diagonal in the discrete Fourier basis. The field range $L$ and grid density therefore define independent truncations; the baseline conventions are collected in Supporting Information, Section~S2.

\subsection{Sampling theory of the position-grid register}
\label{sec:range}

Which register resolves both the prepared state and its conjugate momentum? The field interval must contain the wavepacket, while the Nyquist momentum cutoff must contain its momentum support. This is the sampling argument articulated by Macridin \emph{et al.}~\cite{Macridin2018PRL,Macridin2018PRA} and Klco and Savage~\cite{KlcoSavage2019}. Our contribution is the quantitative window for the present encoding and probe family.

\textit{Range channel.} Periodic identification of the field interval quantizes momentum as $p_j=2\pi\hbar j/L$ and turns the mass term into a sawtooth,
\begin{equation}
\phi^2=\frac{L^2}{12}+\sum_{n\ge1}\frac{(-1)^nL^2}{\pi^2n^2}
\cos\frac{2\pi n\phi}{L}.
\label{eq:sawtooth}
\end{equation}
The resulting exact reformulation is a momentum-space tight-binding model,
\begin{align}
H_{\rm TB}&=\sum_j\Big[\frac{p_j^2}{2}+\frac{\omega_0^2L^2}{24}\Big]
|j\rangle\langle j|
+\sum_{n\ge1}t_n\big(|j\rangle\langle j{+}n|+\mathrm{h.c.}\big),\nonumber\\
t_n&=\frac{(-1)^n\,\omega_0^2L^2}{4\pi^2n^2}.
\label{eq:tb}
\end{align}
A finite grid folds the hoppings through aliasing. The gap shift $\delta_\omega=\mathrm{gap}/(\hbar\omega_0)-1$ is consequently a field-ring band effect, distinct from spatial finite-volume corrections~\cite{Luscher1986I}.

The tight-binding form identifies the range mechanism and exposes the momentum-window channel. An independent wrapped-Gaussian calculation supplies the analytic prediction that we test against dense exact diagonalization (ED). Agreement between two matrix representations is therefore used only as a consistency check, not as independent physical validation.

Periodic sums of continuum Gaussian eigenstates control the large-range shift. The wrapped-overlap calculation gives
\begin{equation}
\delta_\omega\propto\mathrm{poly}(L)\exp[-L^2/(8\sigma^2)],
\qquad \sigma^2=\hbar/(2\omega_0),
\end{equation}
and determines its prefactor without fitting. The fitted decay exponent is $0.08824$. The predicted exponent is $0.08839$. The maximum theory-versus-ED residual is $4.5\times10^{-5}$ of the shift across the validation grid. Numerical anchors and validation bookkeeping are given in Supporting Information, Section~S2.

The free Fock ladder has zero shift by construction and therefore confirms only that the effect is not a generic consequence of finite local dimension. It is not an interacting-basis performance comparison. The physical conclusion is that finite field range produces a predictable on-site spectral correction.

\begin{figure}[t]
\centering
\includegraphics[width=0.95\textwidth]{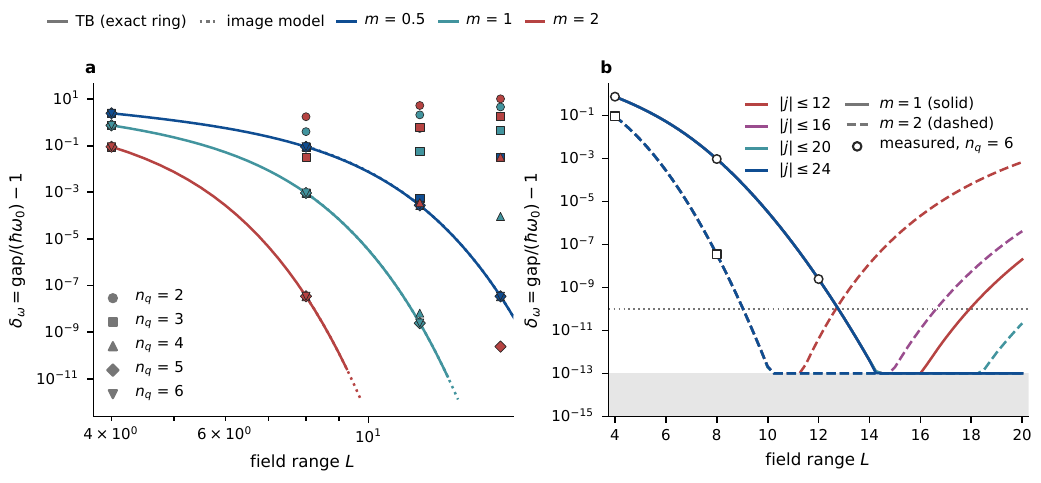}
\caption{\label{fig:collapse}
Two truncations control the on-site gap shift (\ev{exact}). (a)~Converged tight-binding results, wrapped-Gaussian asymptotics, and dense ED. (b)~Momentum-window convergence; the shaded region marks the eigensolver floor. Parameters and validation statistics are given in Sec.~\ref{sec:range} and Supporting Information, Section~S2.}
\end{figure}

\textit{Window channel.} The complementary truncation clips the momentum window and discards Gaussian momentum tails. Increasing the symmetric cutoff removes the residual tight-binding floor at fixed range, while coarse physical grids scatter above the converged curve in Figure~\ref{fig:collapse}. The range law alone therefore cannot select a register; momentum resolution must converge as well.

\textit{Operating window.} We diagnose dynamical mode resolution with the effective number of spectral lines,
\begin{equation}
N_{\rm eff}=\exp\Big(-\sum_j p_j\ln p_j\Big),
\label{eq:neff}
\end{equation}
where $p_j$ is normalized spectral power. This continuous diagnostic has no pass/fail threshold. For the wavepacket probes studied here, the operating band is $\Delta\phi\approx0.5$--$1.0$ at $L\ge8$. The scanned grid and all per-cell values are given in Supporting Information, Section~S2.

Two failure mechanisms bound this band. An excessively coarse momentum window aliases the oscillator content, whereas an insufficient field range wraps the prepared packet. Spectral cleanliness certifies mode resolvability, not continuum accuracy; the independently computed gap shift and the propagator error remain.

\begin{figure}[t]
\centering
\includegraphics[width=0.95\textwidth]{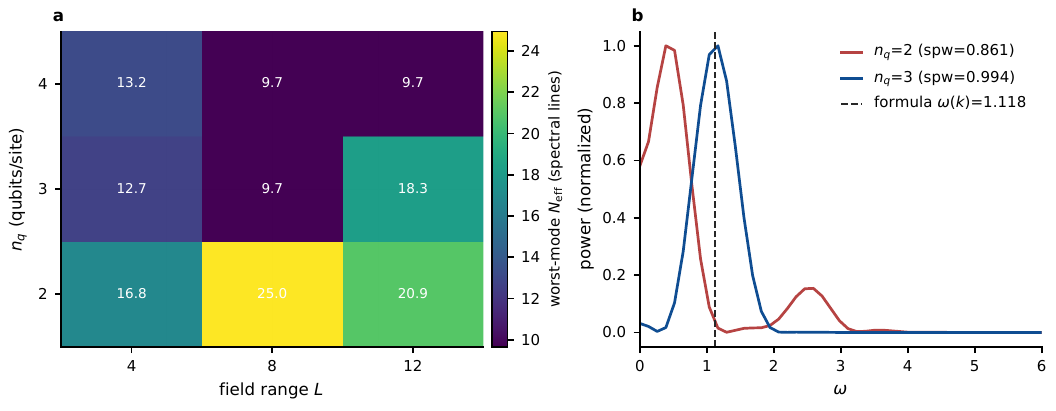}
\caption{\label{fig:phase}
Spectral broadening diagnoses unresolved register dynamics (\ev{exact}). (a)~Worst-mode effective line count over the scanned register grid. (b)~Representative spectra for a coarse and a resolved register. Cell values, probe conventions, and aliasing evidence are given in Supporting Information, Section~S2.}
\end{figure}

The operating window is a register-selection guide for these probes, not a universal minimum grid. The range and window laws explain both failure corners, and the continuous diagnostic avoids converting them into a sharp boundary.

\subsection{State preparation against the digitization}
\label{sec:prep}

Can an adiabatic preparation benchmark make a coarse register appear better than a resolved one? We measure convergence for a linear coupling turn-on in the digitized $\phi^4$ chain using exact propagation. The protocol and step-doubling checks are given in Supporting Information, Section~S4.

At weak coupling, the ramp time required for sustained fidelity $F\ge0.99$ is essentially independent of register resolution. At strong coupling, the coarsest grid appears to converge more than an order of magnitude faster. Its target ground state is also less distorted from the free vacuum, so the apparent advantage measures target distortion rather than improved preparation.

\begin{figure}[t]
\centering
\includegraphics[width=0.9\textwidth]{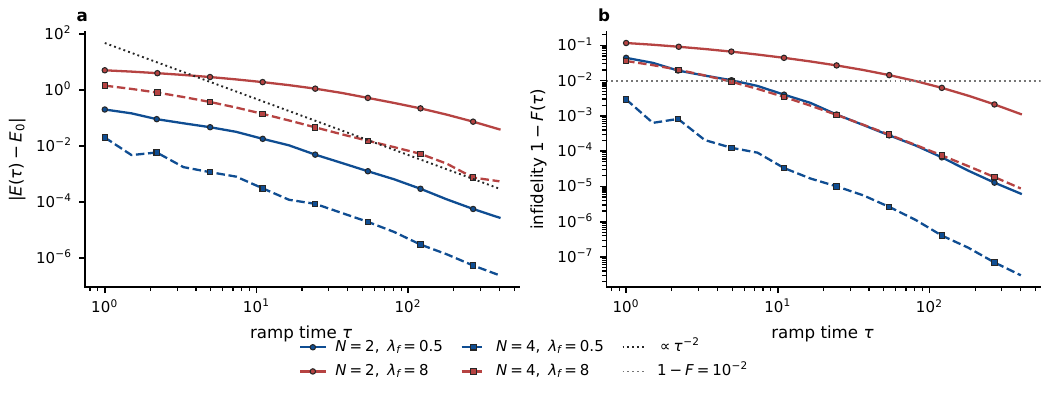}
\caption{\label{fig:adiabatic}
Coarse-grid adiabatic preparation can look artificially efficient because its target is less distorted (\ev{exact}). (a)~Energy error under a linear coupling ramp. (b)~Ground-state infidelity. Ramp conventions, convergence checks, and resolved-register comparisons are given in Supporting Information, Section~S4.}
\end{figure}

Ramp times must consequently be quoted together with the digitized target. Preparation efficiency cannot be compared across registers without accounting for target-state distortion.

\section{Circuit constructions and gate accounting}
\label{sec:gates}

What does an exact diagonal nonlinear kick cost in this encoding? Both interactions in Eq.~\eqref{eq:H} produce diagonal unitaries $U_f=\sum_x e^{if(x)}|x\rangle\langle x|$ with
\begin{align}
f_{\rm SG}(j)&=-\theta\cos(\beta\phi_j),&
f_{\phi^4}(j)&=-\theta\Big(\tfrac{\mu^2}{2}\phi_j^2+\tfrac{\lambda}{4}\phi_j^4\Big),
\label{eq:kicks}
\end{align}
where $\theta$ absorbs the propagation weight and $\hbar$. We account for the known Walsh synthesis of Welch \emph{et al.}~\cite{welch2014efficient}, derive the polynomial-support and scheduling corollaries, and verify the implementation. Compiler-specific totals are Qiskit illustrations rather than architecture-independent results.

\subsection{Walsh synthesis of diagonal unitaries}
\label{sec:walsh}

How does the known Walsh construction implement an arbitrary diagonal phase exactly? The Walsh expansion is
\begin{equation}
f(j)=\sum_{S\subseteq\{0,\dots,n-1\}}c_S\,(-1)^{\langle S,j\rangle},
\qquad
U_f=e^{ic_\emptyset}\prod_{S\ne\emptyset}e^{ic_SZ_S},
\label{eq:walsh}
\end{equation}
with $Z_S=\prod_{q\in S}Z_q$. A CNOT ladder gathers each parity onto a pivot, one rotation applies its phase, and the reversed ladder uncomputes it. The finite expansion terminates exactly and requires neither ancillas nor a lookup register. Thus synthesis adds no approximation beyond digitization and propagation splitting. This makes its gate accounting a well-defined baseline for the nonlinear kicks.

\subsection{Closed-form gate counts}
\label{sec:counts}

Which closed forms follow from that construction?
\begin{proposition}[Closed-form gate counts]
\label{prop:counts}
Let $U_f$ be a diagonal unitary on $n$ qubits whose $2^n-1$ nonconstant Walsh coefficients are all retained. Then
\begin{align}
N_{\Rz}(n)&=2^{n}-1,\\
N_{\CX}(n)&=(n-2)\,2^{n}+2,\\
D(n)&\le(n-1)\,2^{n}+1,\qquad D(n)=\Theta(n\,2^n).
\end{align}
The measured small-register depth formulas and upper bounds are derived in Supporting Information, Section~S1.
\end{proposition}

\begin{proposition}[Transpiled-count illustration]
\label{prop:tr}
For the stated Qiskit compilation convention, structural cancellations give
\begin{align}
N_{\Rz}^{\rm T}(n)&=2^{n}-1,\\
N_{\CX}^{\rm T}(n)&=(3n-4)\,2^{\,n-2}\ \ (n\ge2),\qquad N_{\CX}^{\rm T}(1)=0,\\
D_{\rm T}(n)&=(5n-18)\,2^{\,n-2}+12n-15\ \ (3\le n\le6).
\end{align}
The rotation count is invariant. The depth expression is exact within the measured range and an upper bound beyond it.
\end{proposition}

\begin{corollary}[$\phi^4$ kick: polynomial Walsh support]
\label{cor:phi4}
The grid field is affine in the qubit bit values, so $f_{\phi^4}$ has Walsh support on subsets of size at most four. Generically,
\begin{align}
N_{\Rz}^{\phi^4}(n)&=\sum_{j=1}^{\min(4,n)}\binom{n}{j},\\
N_{\CX}^{\phi^4}(n)&=2\sum_{j=1}^{\min(4,n)}(j-1)\binom{n}{j}.
\end{align}
For $n\le4$, these coincide with Proposition~\ref{prop:counts}.
\end{corollary}

\begin{corollary}[Parallel on-site layer]
\label{cor:layer}
One Strang half-kick applies the same gate on disjoint registers. Its layer counts therefore scale linearly with the number of sites while its depth is independent of that number.
\end{corollary}

These formulas separate generic support, polynomial support, and lattice parallelization. They provide the exact basis for the following synthesis comparison.

Table~\ref{tab:counts} compares Walsh and multiplexed Gray-code synthesis. Gray code is CNOT-optimal and is likewise exact and ancilla-free~\cite{Shende2006,Mottonen2004}. The contribution here is the closed-form accounting, the $\phi^4$ polynomial-support bound, parallel scheduling, and implementation verification. All transpiled values use Qiskit~2.5.1 at optimization level~1.

Alternative constructions change the resource trade-off rather than removing it. LCU and qubitization introduce oracle and ancilla costs~\cite{Gilyen2019,LowChuang2019}. Qubit-qumode gates avoid binary field digitization but introduce mode-cutoff and calibration requirements~\cite{Rainaldi2026}. Fault-tolerant rotation synthesis adds the standard precision-dependent cost~\cite{RossSelinger2016}. These comparisons make the Walsh totals a baseline, not a claim of optimality.

\begin{table}[t]
\caption{\label{tab:counts}
Per-site full-support diagonal unitary. Raw denotes the Walsh construction and T its Qiskit illustration. Starred depths are measured; the closed forms provide upper bounds there. The multiplexed column is CNOT-optimal Gray-code synthesis.}
\footnotesize
\begin{center}
\begin{tabular}{r|rrr|rrr|r}
\toprule
$n$ & raw $\CX$ & raw $\Rz$ & raw $D$ & T $\CX$ & T $\Rz$ & T $D$ & mux $\CX$\\
\midrule
1 & 0 & 1 & 1 & 0 & 1 & 1 & 0\\
2 & 2 & 3 & 4 & 2 & 3 & 4 & 2\\
3 & 10 & 7 & 15 & 10 & 7 & 15 & 6\\
4 & 34 & 15 & 43 & 32 & 15 & 41 & 14\\
5 & 98 & 31 & 111 & 88 & 31 & 101 & 30\\
6 & 258 & 63 & 281 & 224 & 63 & 249 & 62\\
7 & 642 & 127 & $692^*$ & 544 & 127 & $598^*$ & ---\\
8 & 1538 & 255 & $1660^*$ & 1280 & 255 & $1410^*$ & ---\\
\bottomrule
\end{tabular}
\end{center}
\end{table}

\section{Circuit-level case studies}
\label{sec:frontier}

We now isolate approximate propagation and noise from digitization error. The benchmarks ask when a trained nonlinear step improves a Strang splitting, when linear ZNE fails for a particular observable, and how refinement closes the remaining circuit--ED differences. Benchmark validation values are collected in Supporting Information, Section~S7.

\subsection{Trotter versus trained splitting-sVQA}
\label{sec:svqa}

When does replacing a nonlinear kick by a trained diagonal ansatz improve a one-step propagator? We compare Strang, Yoshida, and trained splitting-sVQA steps on held-out states. The scan conventions and per-cell values are given in Supporting Information, Section~S7.

The sVQA outperforms in the scanned cells where the nonlinear kick carries a clear majority of the Strang error. The observed crossover lies near a nonlinear share of $55\%$. Its depth ratio relative to Yoshida propagation is $2.85$--$2.91\times$ across the scan. These results do not support the conjectured larger advantage in this scan.

The mechanism limits the possible gain. The trained diagonal kick cannot remove off-diagonal error from the shared linear substep. It can reduce only the nonlinear component, which explains the observed dependence on the error budget.

Three limitations bound the conclusion. The optimizer budget leaves the intermediate-coupling losses partly unresolved. The Yoshida comparison is outside its asymptotic regime at the scanned step size. Classical training is not amortized and becomes useful only when a trained kick is reused.

\begin{figure}[t]
\centering
\includegraphics[width=0.95\textwidth]{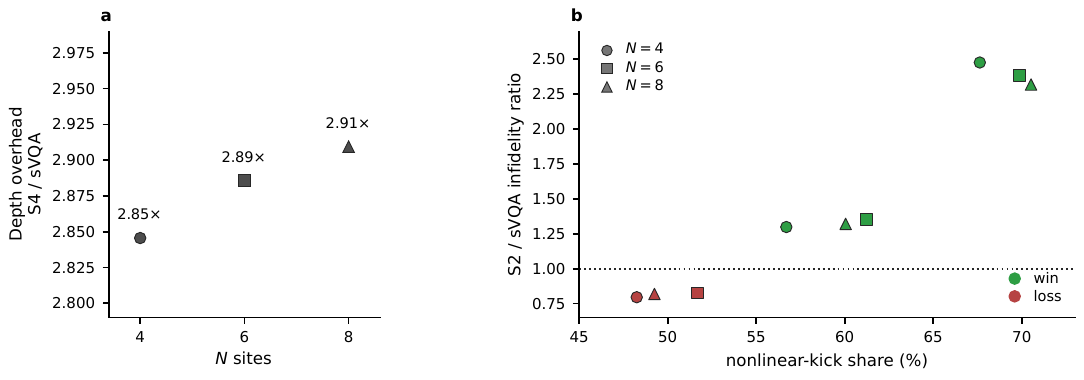}
\caption{\label{fig:svqa}
The variational step helps when the nonlinear kick dominates the one-step error in this scan (\ev{noiseless-sim}). (a)~Depth ratio relative to Yoshida propagation. (b)~Held-out S2/sVQA infidelity ratio; the dotted line marks equal accuracy. Scan conventions and full values are given in Supporting Information, Section~S7.}
\end{figure}

\subsection{Noise response and linear zero-noise extrapolation}
\label{sec:zne}

Why does linear ZNE return the wrong sign for this field observable? The noise models are illustrative and not calibrated to a device. Sampled responses and exact density-matrix responses are kept distinct throughout.

Under continuity and an infinite-noise limiting value of opposite sign, folded noise drives the response through zero. The linear estimate consequently has the wrong sign on this circuit and observable. Higher-order fits do not provide a trustworthy correction within their propagated uncertainty. These conclusions are scoped to the tested noise models and do not imply universal ZNE failure.

The practical conclusion is to report the folded response before interpreting an extrapolant. For this benchmark, the sign crossing is a diagnostic of response-shape bias rather than sampling noise.

\subsection{Convergence diagnostics}
\label{sec:convergence}

Which error layer explains the remaining circuit--ED differences? We attribute each residual before assessing refinement. Circuit and ED comparisons share the same prepared state and digitized Hamiltonian, so their direct difference isolates propagation splitting.

For the Klein supercritical step, the nonlinear residual at production depth is dominated by Strang splitting. Doubling the step count closes the residual to the common target of Table~\ref{tab:klein}. The linear model already meets that target at production depth. Coarser-register differences additionally contain model distortion, as quantified by the incremental comparisons in Supporting Information, Section~S7.

\begin{table}[t]
\caption{\label{tab:klein}
Klein-step transmission residual at the resolved register (\ev{noiseless-sim} versus \ev{exact}). The common acceptance target is $\max_t|\Delta T|\le0.03$.}
\footnotesize
\begin{center}
\begin{tabular}{l|c}
\toprule
model & $\max_t|\Delta T|$\\
\midrule
linear ($r=32$) & $1.378\times10^{-3}$\\
$\phi^4$ ($r=32$) & $7.676\times10^{-2}$ (at $t=3.0$)\\
$\phi^4$ ($r=64$) & $1.637\times10^{-3}$\\
\bottomrule
\end{tabular}
\end{center}
\end{table}

For the Duffing chain, coarse-register model distortion and propagation splitting must be separated. At the coarsest register, the digitized double well is itself distorted. At higher resolution, the circuit--ED residual is predominantly splitting and closes under Trotter refinement. The production circuits do not meet the fidelity target of $0.9$, but refinement at the finest register does. The circuit--refinement fidelity at that register is $0.7498$, comparable to its circuit--ED distance. Full worst-case values are given in Supporting Information, Section~S6.

\begin{figure}[t]
\centering
\includegraphics[width=0.9\textwidth]{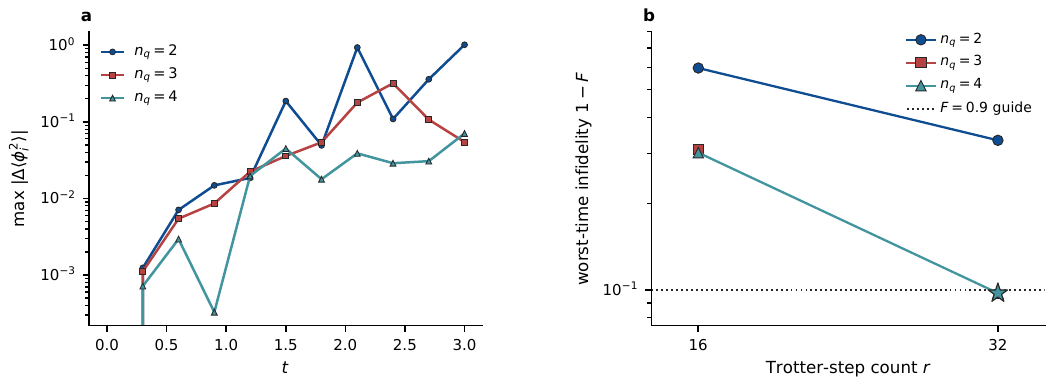}
\caption{\label{fig:duffing}
The Duffing circuits approach their digitized targets under Trotter refinement (\ev{noiseless-sim} versus \ev{exact}). (a)~Observable error versus time. (b)~Worst-time infidelity at production and refined step counts. The residual is attributed to splitting and coarse-model distortion; full values are given in Supporting Information, Section~S6.}
\end{figure}

\begin{figure}[t]
\centering
\includegraphics[width=0.95\textwidth]{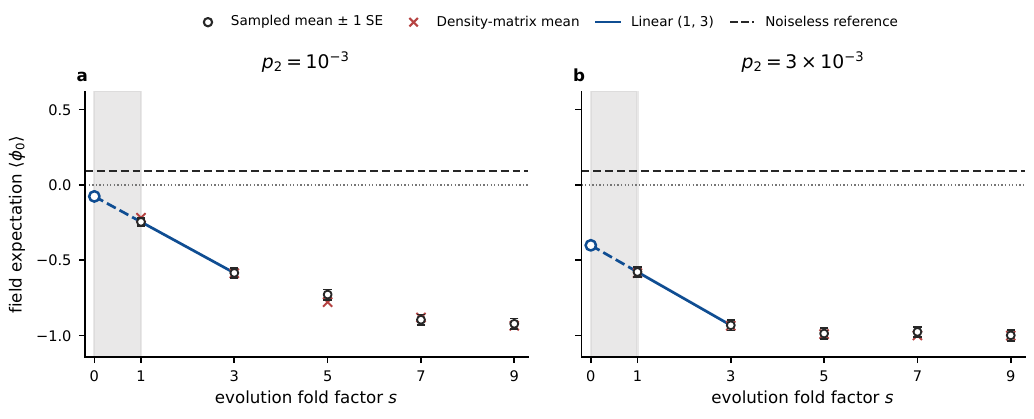}
\caption{\label{fig:zne}
Linear extrapolation returns the wrong sign after the folded response crosses zero (\ev{noisy-sim}). Sampled and density-matrix responses are shown at two noise strengths; the dashed line is the noiseless reference. The seven-model analysis is given in Supporting Information, Section~S5.}
\end{figure}

The two benchmarks therefore support different refinement actions. Register refinement addresses model distortion, whereas Trotter refinement addresses circuit--ED splitting.

\section{Discussion and outlook}
\label{sec:hardware}

How do these results connect scalar-field digitization to circuit-level validation? Klco and Savage establish the sampling theory of digitized scalar fields, while Macridin \emph{et al.} analyze local bosonic truncations in their electron-phonon simulations~\cite{KlcoSavage2019,Macridin2018PRL,Macridin2018PRA}. Our contribution is the joint diagnosis of digitization, target-state, propagation, and mitigation errors in the studied benchmarks, not a new scalar-field digitization method. Yeter-Aydeniz \emph{et al.} present scalar quantum field theories as benchmarks for near-term quantum computers~\cite{YeterAydeniz2019}. That benchmark perspective motivates small, classically checkable systems with explicit validation; the corresponding results here remain classical simulations or exact references.

The conditional splitting-sVQA result also has a broader variational context. McClean \emph{et al.} formulate the theory of variational hybrid quantum-classical algorithms, and Kandala \emph{et al.} demonstrate hardware-efficient variational eigensolver circuits~\cite{McClean2016,Kandala2017}. These works frame the depth--expressibility--optimization tradeoff, but do not imply that splitting-sVQA always improves accuracy. In our finite scan, improvement occurs when the nonlinear kick dominates the one-step error; the observed win/loss structure and training limitations remain part of the result.

Noise extrapolation has likewise been used productively in computations of an atomic nucleus and Schwinger-model dynamics~\cite{Dumitrescu2018,Klco2018}. Those other physical settings neither validate our illustrative noise models nor remove response-shape bias. The wrong-sign example is complementary: a linear extrapolant can be biased when the folded response is nonlinear or crosses zero. The sampled and density-matrix responses identify that bias on the tested circuit and observable, so the folded response must be examined before choosing an extrapolation model. Higher-order extrapolation is not thereby guaranteed to correct this benchmark.

Alternative encodings sharpen the meaning of the resource baseline. Marshall \emph{et al.} formulate continuous-variable quantum simulation of quantum field theory, while Rainaldi \emph{et al.} develop hybrid qubit-qumode simulation of the sine-Gordon model~\cite{Marshall2015,Rainaldi2026}. These are alternative encoding strategies, not assumed uniform improvements in cost or accuracy. They should be compared with the qubit-register baseline under common physical and verification requirements.

Explicit resource accounting is necessary for that comparison. Table~\ref{tab:resources} reports classical transpiler measurements of the implemented circuits. These totals provide resource scaling and model-dependent depth implications, not hardware-readiness predictions.

\begin{table}[t]
\caption{\label{tab:resources}
Transpiled resources for the benchmark circuits (Qiskit~2.5.1, optimization level~1). Evolution totals multiply the per-step values by the benchmark step count. The ground-state row has no Trotter-step structure.}
\footnotesize
\begin{center}
\begin{tabular}{lrrrrrrr}
\toprule
experiment & $N$ & $\nq$ & qubits & Trotter steps & step depth & step $\CX$ & evolution depth\\
\midrule
sine-Gordon kink & 8 & 2 & 16 & 24 & 225 & 286 & 5400\\
Klein supercritical step & 8 & 2 & 16 & 32 & 225 & 286 & 7200\\
Duffing chain vs HFB & 3 & 2 & 6 & 16 & 105 & 106 & 1680\\
KG-ADAPT ground state & 4 & 2 & 8 & n/a & 129 & 142 & n/a\\
splitting-sVQA step & 4 & 2 & 8 & 1 & 129 & 142 & 129\\
\bottomrule
\end{tabular}
\end{center}
\end{table}

Exact classical verification remains available for the small-system benchmarks through statevector simulation, ED, or controlled matrix-product references. Nonlinear dynamics on the larger lattice defeats the ED references used here. Matrix-product methods then remain a possible cross-check rather than an exact certificate.

The on-site gap shift can be predicted and corrected instead of absorbed into an empirical mismatch. The outlook is a comparison of encodings at fixed physical accuracy and fixed verified circuit cost.

\section{Conclusion}
\label{sec:conclusion}

We have developed an error-resolved methodology for simulating nonlinear Klein--Gordon dynamics on position-grid qubit registers. Its principal contribution is to connect analytic digitization theory, explicit circuit synthesis, and independent classical validation within a common error-accounting framework. The exact momentum-space tight-binding formulation identifies finite field range as a band-structure effect, while wrapped-Gaussian asymptotics predict the associated gap shift without fitting. Momentum-window diagnostics and level-resolved comparisons separately demonstrate that spectral cleanliness certifies mode resolvability, not continuum accuracy. Together, these results replace register selection by qubit count alone with a state- and observable-specific accuracy assessment.

This framework also changes how preparation and propagation benchmarks should be interpreted. The adiabatic calculations demonstrate that coarse registers can appear to converge faster because their interacting target states are less distorted; ramp error and target-state distortion must therefore be reported separately. For dynamics, the closed-form Walsh gate counts, polynomial Walsh support of the $\phi^4$ kick, and parallel on-site scheduling provide an exact and auditable synthesis baseline. Direct circuit--exact-diagonalization comparisons then distinguish propagator splitting from digitization-induced model error, identifying whether Trotter refinement or register refinement is the appropriate correction.

The variational and noise studies show why optimization and mitigation must be evaluated against the same error budget. Splitting-sVQA improves held-out propagation in the observed regime where the trainable nonlinear kick addresses the dominant one-step error, but it cannot remove error from the shared linear substep. The zero-noise-extrapolation analysis demonstrates that response-shape bias can invalidate a linear extrapolant; sampled and density-matrix calculations both expose the zero crossing responsible for the wrong-sign estimate. Examining the folded response is therefore a necessary diagnostic before selecting an extrapolation model.

These results contribute a reproducible validation strategy for qubit-based scalar-field simulation: predict register-induced spectral corrections, verify physical convergence, audit circuit costs, and attribute residuals before applying optimization or mitigation. The reported resource estimates provide classical baselines for future comparisons with larger qubit registers and with continuous-variable or hybrid encodings at fixed physical accuracy and verified circuit cost. All results are exact classical calculations or classical circuit simulations, not hardware measurements or evidence of quantum advantage. Extending this framework to larger nonlinear lattices will require controlled approximate classical references alongside the exact benchmarks used here.

\section*{Conflict of Interest}

The authors declare no conflict of interest.

\section*{Data availability}

The numerical data supporting this study are openly available at \url{https://github.com/WSukmas/kgdigit-data/}. They include the cached numerical results behind every table and figure.

\section*{Code availability}

The simulation and analysis code generating this work and its Supporting Information is openly available at \url{https://github.com/WSukmas/kgdigit-data/}. It includes the digitization and circuit-synthesis library, figure-generation and analysis pipelines, and technical notes containing the full proofs.

\section*{Acknowledgments}
This research is funded by Thailand Science research and Innovation Fund
Chulalongkorn University (IND\_FF\_69\_073\_2300\_019) and the
Ratchadaphiseksomphot Endowment Fund, Chulalongkorn University (The Exchange
Faculty Travel Grant; Grant No. RSF-EFT3-69-01-23-01). We also acknowledge the
supports from the Asahi Glass Foundation and Thailand Toray Science Foundation
(TTSF).

\printbibliography

\end{document}


\maketitle

\renewcommand{\thetable}{S\arabic{table}}
\setcounter{table}{0}
\renewcommand{\thefigure}{S\arabic{figure}}
\setcounter{figure}{0}
\renewcommand{\thesection}{S\arabic{section}}
\setcounter{section}{0}

\section{Derivation of the Walsh gate counts}
\label{sec:proof}

\emph{Walsh--Fourier expansion.} Every function $f:\{0,1\}^n\to\mathbb{R}$ expands exactly as
\begin{equation}
f(j)=\sum_{S\subseteq\{0,\dots,n-1\}}c_S\,(-1)^{\langle S,j\rangle},
\qquad
c_S=2^{-n}\sum_{j=0}^{2^n-1}f(j)\,(-1)^{\langle S,j\rangle}.
\label{eq:fwht}
\end{equation}
The character matrix is its own inverse up to normalization, so the expansion terminates exactly. The exponential factors commute, giving
\begin{equation}
U_f=\sum_j e^{if(j)}|j\rangle\langle j|
=e^{ic_\emptyset}\prod_{S\neq\emptyset}e^{ic_SZ_S}.
\label{eq:uf}
\end{equation}
There is no synthesis approximation.

\emph{Synthesis of one factor.} A CNOT ladder gathers the parity of subset $S$ onto a pivot. One rotation applies the phase, and the reversed ladder uncomputes the parity. A weight-$w$ factor therefore costs one rotation and $2(w-1)$ CNOTs. The constant coefficient contributes only a global phase.

\emph{Counting.} Full Walsh support gives
\begin{equation}
N_{\Rz}=\sum_{w=1}^{n}\binom{n}{w}=2^n-1,
\qquad
N_{\CX}=\sum_{w=1}^{n}2(w-1)\binom{n}{w}=(n-2)2^n+2.
\end{equation}
The measured critical-path depths are
\begin{align}
D(1)&=1,\qquad D(2)=4,\\
D(n)&=(11n-37)2^{n-3}+10n-11,\qquad 3\le n\le6.
\end{align}
Beyond that measured range, the general expression is an upper bound. The bounds at the two largest tabulated registers are $692\le699$ and $1660\le1701$, respectively.

The $\phi^4$ corollary follows because the grid field is affine in the bit values. A degree-$w$ Boolean monomial expands through $x_q=(1-Z_q)/2$ into operators supported on at most $w$ qubits. The quartic kick therefore has Walsh support on subsets of size at most four.

All counts are verified against the implementation. The transpiler illustration uses Qiskit~2.5.1 at optimization level~1. Its CNOT formula is verified through the tabulated register range, and its depth formula is empirical outside the measured range.

\section{Digitization mechanisms and validation}
\label{sec:pr}

\subsection{Conventions and range-channel validation}

The canonical lattice spacing is $a=1$, and the gradient coefficient is $c=1$. The reduced Planck constant is $\hbar=\sqrt{2}$, and the baseline mass is $m=0.5$. These conventions reproduce the baseline of Ref.~\cite{Kapil2018}.

The converged anchor at $L=8$ is $\mathrm{gap}/(\hbar\omega_0)=1.09016$. The measured coarse value is $1.0878$ at $\nq=2$. The measured value at $\nq=6$ is $1.0901$. The validation grid contains $80$ combinations of range, mass, and register density. Its maximum theory-versus-measurement residual is $4.5\times10^{-5}$ of the shift.

The fitted decay exponent is $0.08824$. The wrapped-Gaussian prediction is $0.08839$. Their relative difference is below $0.2\%$. The image-model error at $L=8$ is $3.4\%$ of the shift. It is at most approximately $1\%$ for the largest validated ranges.

Massless rows are quoted as absolute gaps because no oscillator scale defines a fractional shift. Five massive rows have shifts below the absolute dense-diagonalization noise floor. They agree with theory absolutely and are excluded only from the logarithmic residual ratio. Values below $10^{-13}$ are treated as eigensolver-floor values in the cutoff-ladder panel. A separate dotted line marks $10^{-10}$ as the conservative dense-diagonalization floor.

At matched local dimension, the free Fock-ladder shift satisfies $|\delta_\omega|\le3.4\times10^{-16}$. This is a consistency check on the mechanism, not an interacting-basis benchmark.

\subsection{Window-channel anchors}

At the anchor range, the exact truncation error is $1.95\times10^{-2}$ at $\nq=2$. It falls to $6.71\times10^{-9}$ at $\nq=4$. The cutoff ladder uses
\begin{equation}
j_{\max}\in\{12,16,20,24\},\qquad m\in\{1,2\}.
\end{equation}
At $m=2$, the smallest cutoff leaves its converged curve near $L=10.5$. At $m=1$, the corresponding departure occurs near $L=16$. Increasing the cutoff removes this artificial floor at fixed range.

For the extreme coarse cell, the range is $L=16$ and the mass is $m=2$. The shift is $10.3$ at $\nq=2$. Its converged value is $3.4\times10^{-8}$. This cell illustrates why range convergence cannot be inferred without momentum-window convergence.

\subsection{Spectral diagnostic and probe conventions}

The prepared plane-wave packet and evolution grid are
\begin{align}
\phi_0(x)&=0.3\cos(2\pi mx/N),\qquad \pi_0=0,\qquad \sigma=1.19,\\
t&\in[0,12],\qquad \dd t=0.125.
\end{align}
The spectral map uses $N=4$ sites. The representative spectra use $N=6$ sites at mode $m=1$. Exact exponentiation generates the mode signal, and a normalized power spectrum defines $N_{\rm eff}$. A single Hann-windowed line has the baseline $N_{\rm eff}\approx9.7$.

The worst-mode cell values are
\begin{align}
N_{\rm eff}(3,8)&=9.7,& N_{\rm eff}(4,8)&=9.7,& N_{\rm eff}(4,12)&=9.7,\nonumber\\
N_{\rm eff}(3,12)&=18.3,& N_{\rm eff}(4,4)&=13.2,&&
\end{align}
and the coarsest registers span $N_{\rm eff}=16.8$--$25.0$. The clean cells have single-peak weight at least $0.996$. The representative coarse spectrum has weight $0.861$. The resolved spectrum has weight $0.994$ at formula frequency $\omega(k)=1.118$.

For resolved probes, fitted frequencies match the lattice dispersion within $0.06$--$0.4\%$ for nonzero modes. The zero-mode offset at $N=4$ is $2.1\%$. The corresponding offset at $N=6$ is $8.4\%$. This offset remains monochromatic and is the independently computed range-channel gap shift.

\subsection{Aliasing and participation-ratio evidence}

At the illustrative coarse cell, the local momentum spacing is $2\pi\hbar/L=1.11$. Its Nyquist cutoff is $p_{\max}=2.22$. The prepared momentum width is $\hbar/(2\sigma)=0.59$. The excited oscillator momentum extent spans $2.1$--$2.4$ over the relevant mode band.

The coarse on-site ladder and its gap frequencies are
\begin{align}
E&=\{0.3477,1.1169,1.6639,3.5727\},\\
\{\Delta E/\hbar\}&=\{0.544,0.387,1.350\}.
\end{align}
Their incommensurate gaps dephase the mode signal. The continuum oscillator frequency is instead $\omega_0=0.5$.

Participation ratios embed each digitized eigenstate as its band-limited continuum representative. The representative contains the ring momentum modes weighted by the discrete Fourier coefficients. It is projected onto the first $M=16$ continuum oscillator eigenfunctions. Quadrature uses $4096$ auxiliary grid points. The participation ratio and ladder coverage are
\begin{equation}
\mathrm{PR}=1/\sum_m|c_m|^4,\qquad \mathrm{coverage}=\sum_m|c_m|^2.
\end{equation}

The coarse third excited state has $\mathrm{PR}=4.75$. Its largest continuum overlap is $0.313$ on ladder index $m=4$. The corresponding resolved-register state has $\mathrm{PR}=1.91$. Its ladder coverage is $0.995$. Directly sampling continuum eigenfunctions on the coarse grid would alias the ladder and can produce spurious coverage above unity.

\subsection{Low-energy continuum errors}

\begin{figure}[t]
\centering
\includegraphics[width=0.98\columnwidth]{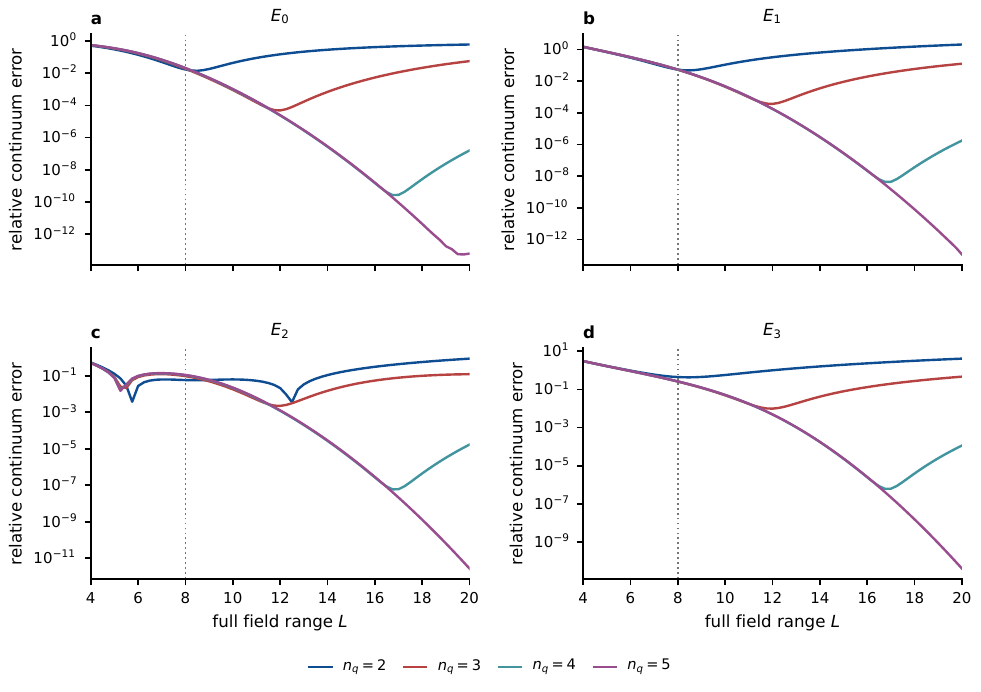}
\caption{\label{fig:si-low-spectrum}
Low-energy continuum errors depend on both register density and field range (\ev{exact}). Relative errors are shown for the four lowest one-site oscillator levels. The nonmonotonic curves reflect the changing field spacing and momentum window at fixed register size.}
\end{figure}

Figure~\ref{fig:si-low-spectrum} compares the four lowest one-site digitized energies with the continuum oscillator ladder. The scan uses $65$ uniformly spaced field ranges. Its continuum reference is
\begin{equation}
E_{n,\mathrm{HO}}=\hbar m\left(n+\tfrac12\right),\qquad n=0,1,2,3.
\end{equation}
At the anchor range and coarsest register, the digitized energies are
\begin{equation}
\{E_n\}_{n=0}^{3}=\{0.3477,1.1169,1.6639,3.5727\}\qquad(L=8,\ \nq=2).
\end{equation}
A display floor of $10^{-16}$ clips only numerical zeros.

Increasing the field range at fixed register size also coarsens the field spacing and changes the momentum window. The resulting level-dependent errors need not decrease monotonically. This comparison reinforces that spectral cleanliness certifies mode resolvability, not continuum accuracy.

\section{Circuit subroutines}
\label{sec:circuits}

\begin{figure}[t]
\centering
\includegraphics[width=0.98\columnwidth]{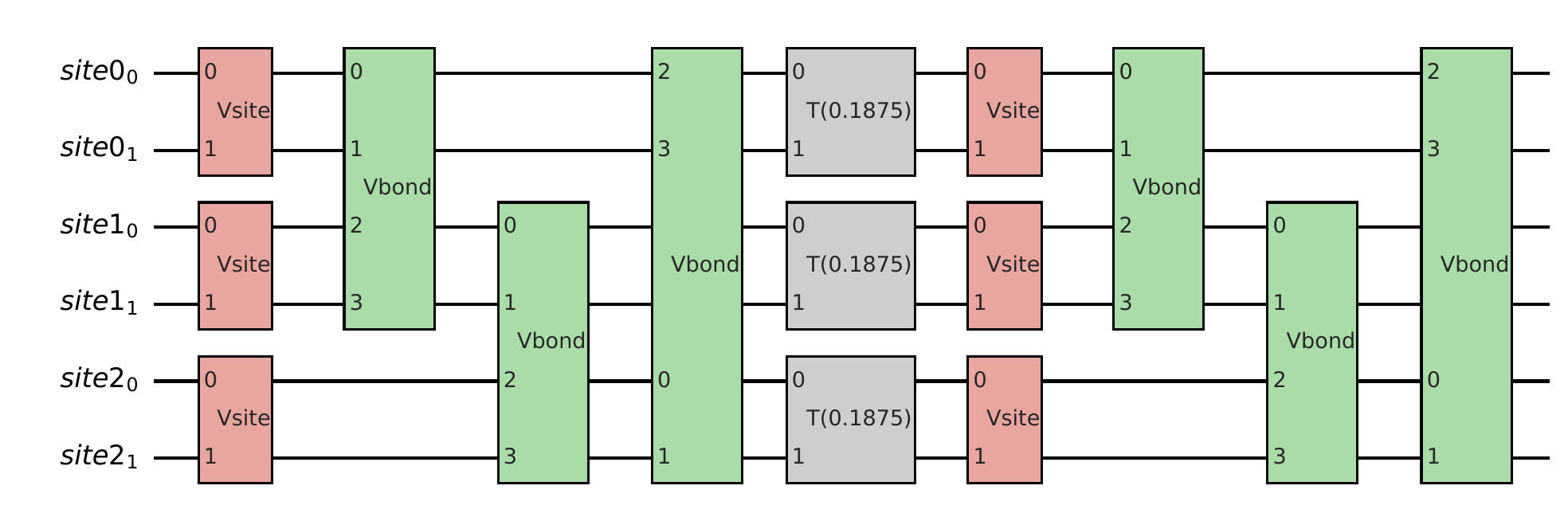}
\caption{\label{fig:strang}
A production Duffing Strang step is assembled entirely from implemented subroutines (\ev{noiseless-sim}). On-site kicks and gradient bonds form the potential half-steps around the kinetic sandwiches. Colors distinguish the three subroutine families. Parameters and transpiled totals are given in the accompanying text.}
\end{figure}

The circuit figures are drawn programmatically from the production builders using Qiskit~2.5.1. Figure~\ref{fig:strang} shows one Duffing Strang step at subroutine level. The chain has $N=3$ periodic sites at $\nq=2$. Its double-well parameters are $\mu^2=-0.3$ and $\lambda=1.0$. The production step is $\dd t=0.1875$, and the evolution repeats it $r=16$ times. Transpilation gives depth $105$ and $106$ CNOTs per step.

\begin{figure}[t]
\centering
\textbf{(a)}\\[2pt]
\includegraphics[width=0.6\columnwidth]{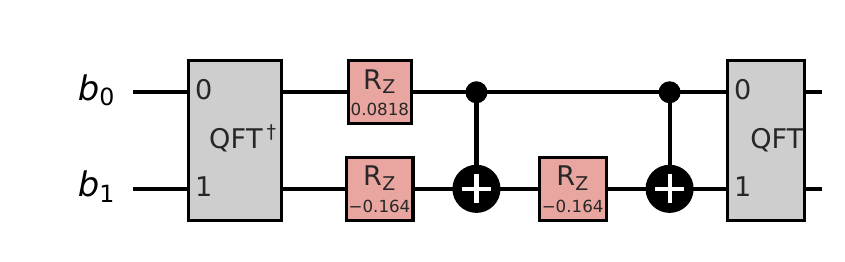}\\[8pt]
\textbf{(b)}\\[2pt]
\includegraphics[width=0.98\columnwidth]{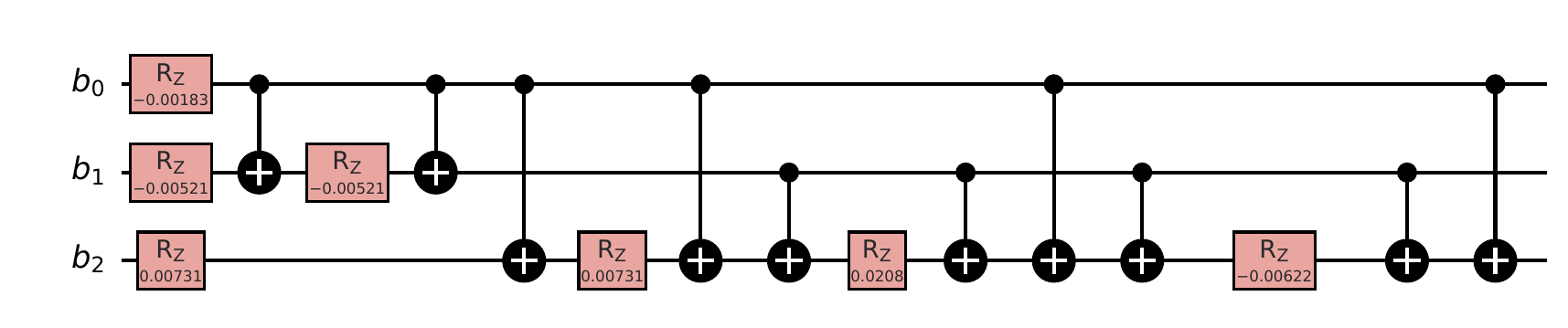}\\[8pt]
\textbf{(c)}\\[2pt]
\includegraphics[width=0.45\columnwidth]{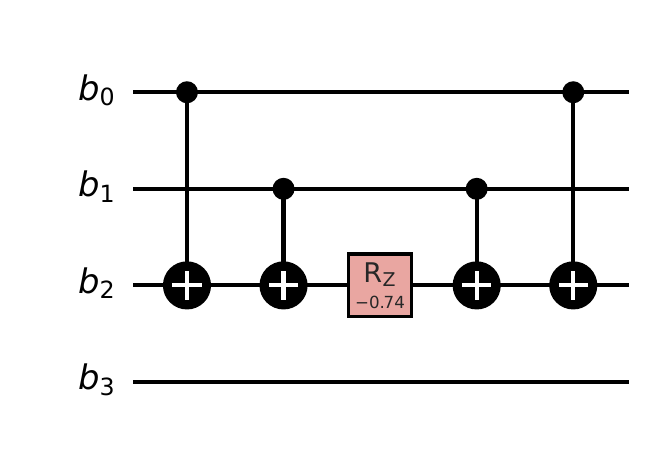}
\caption{\label{fig:subroutines}
The kinetic and nonlinear subroutines follow the closed-form construction (\ev{noiseless-sim}). (a)~Diagonal momentum phase between inverse and forward Fourier transforms. (b)~Walsh-synthesized sine-Gordon kick. (c)~Gather--rotate--ungather pattern for one parity factor. Circuit parameters are given in the accompanying text.}
\end{figure}

Figure~\ref{fig:subroutines} decomposes the kinetic and nonlinear blocks. The sine-Gordon example uses $\nq=3$ and $\beta=1.0$. Its field range is $L=8$, and its kick duration is $\dd t=0.1$. The full kick contains seven rotations. It also contains ten CNOTs, as required by the closed-form accounting. The physically irrelevant global phase is omitted.

\section{Adiabatic state-preparation convergence}
\label{sec:adiabatic}

JLP argue the diabatic-error and step-count scaling of adiabatic preparation without explicit convergence curves~\cite{JLP2012}. We measure those curves for exact propagation of the digitized Hamiltonian. No circuits, shots, or noise enter this section.

The chains have periodic boundaries and $N\in\{2,4\}$ sites. The field range is $L=8$. The register uses $\nq\in\{2,3\}$. The remaining lattice conventions are those of Section~S2. The interaction strengths are $\lambda_f\in\{0.5,8\}$. With $V_{\rm int}=\sum_i\hat\phi_i^4/4$, the ramp Hamiltonian is $H(s)=H_{\rm free}+\lambda_f sV_{\rm int}$. The initial state is the exact free ground state, and the target is the exact interacting ground state at the same register resolution.

The linear schedule is discretized at step midpoints. Its propagator is
\begin{equation}
U_j=e^{-iH(s_j)\tau/(J\hbar)},\qquad s_j=(j+\tfrac12)/J.
\end{equation}
The JLP dynamical-phase-undoing construction is not applied. We scan sixteen geometric ramp times over $\tau\in[1,400]$. Fidelity is $F=|\langle\psi_0(\lambda_f)|\psi(\tau)\rangle|^2$, and energy error is measured against the same digitized target.

A fixed-$\tau$ doubling check requires both observables to change by at most $10^{-8}$. The check is performed at $\tau_{\max}=400$. Weak-coupling cells use $\Delta t=0.05$ with $J_{\max}=8000$. The finest strong-coupling cell uses $\Delta t=7.8\times10^{-4}$. Its corresponding step count is $J_{\max}=512000$. The other strong-coupling cells use $\Delta t=3.1\times10^{-3}$. Their step count is $J_{\max}=128000$. Final fidelity-doubling residuals are at most $2.1\times10^{-9}$. Final energy-doubling residuals are at most $9.9\times10^{-9}$. State normalization is asserted to $10^{-10}$ throughout.

At weak coupling, sustained $F\ge0.99$ begins at $\tau=7.35$ for the smaller chain. For the larger coarse-register chain, it begins at $\tau=1.0$. The corresponding resolved-register onset is $\tau=3.3$. The large-time fitted infidelity exponents are
\begin{align}
-1.95\pm0.03,&\quad -1.92\pm0.05&&\text{(smaller chain)},\\
-2.25\pm0.03,&\quad -1.97\pm0.08&&\text{(larger chain)}.
\end{align}
Fits use six points above $\tau=40$, with least-squares standard errors.

At strong coupling, the smaller chain sustains the target from approximately $\tau=80.9$. The larger resolved-register chain has the same onset. The larger coarse-register chain instead reaches it at $\tau=4.94$. Strong-coupling fitted exponents span $-1.28$ to $-1.76$. Energy-error exponents span $-1.29$ to $-2.22$. These cells remain pre-asymptotic over the scanned window.

As a perturbative consistency check, the exact weak-coupling ground-state shift is $0.230$ for the smaller chain. The larger-chain shift is $0.183$. First-order estimates are respectively $0.504$ and $0.265$. The exact shifts have the expected sign and lie below the first-order estimates. Large zero-point motion places this coupling near the edge of the perturbative regime.

The apparent coarse-grid advantage at strong coupling is a factor of approximately $16$ for the larger chain. Its sudden-limit target overlap is $0.91$, compared with $0.67$ at the resolved register. For the smaller chain, the corresponding overlaps are $0.82$ and $0.72$. Thus the coarse target remains closer to the free vacuum. Ramp times must be interpreted together with this target distortion.

This study covers only the raw linear-ramp baseline. It does not assess dynamical-phase undoing or Kitaev--Webb vacuum preparation. The circuit benchmarks instead load product-Gaussian states by isometry, so their preparation cost does not scale with these ramp times.

\begin{figure}[t]
\centering
\includegraphics[width=0.98\columnwidth]{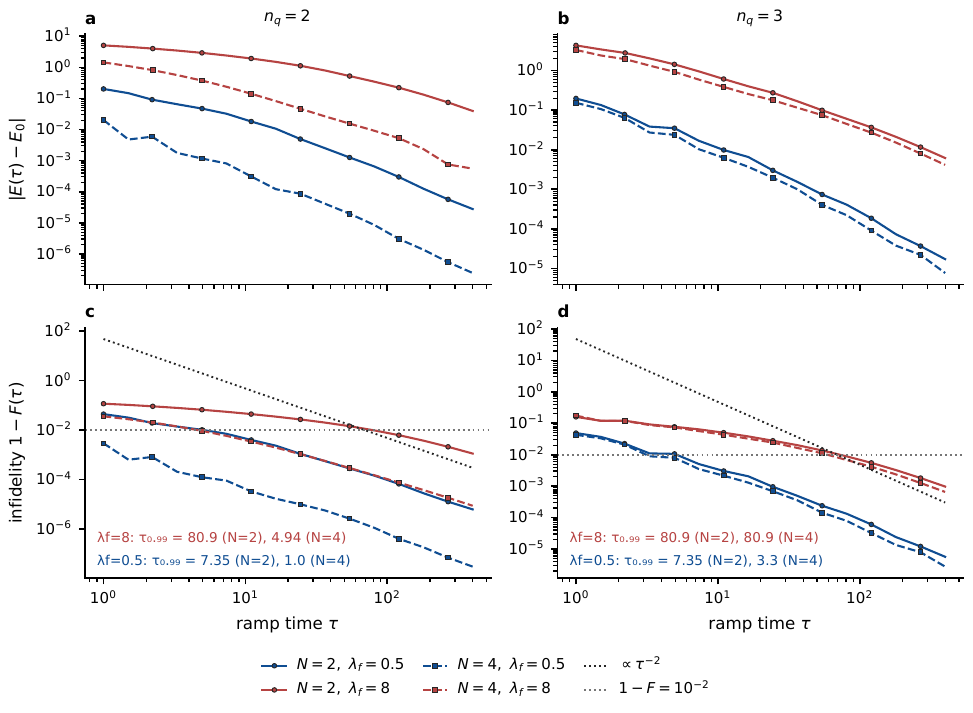}
\caption{\label{fig:adiabatic}
Adiabatic convergence depends on both coupling strength and register resolution (\ev{exact}). (a,b)~Energy error for coarse and resolved registers. (c,d)~Ground-state infidelity for the same registers; dotted guides mark the fidelity target and reference slope. Panel annotations report sustained convergence times. Protocol and step-doubling checks are given in the accompanying text.}
\end{figure}

\subsection{Field and momentum support of the target}

\begin{figure}[t]
\centering
\includegraphics[width=0.98\columnwidth]{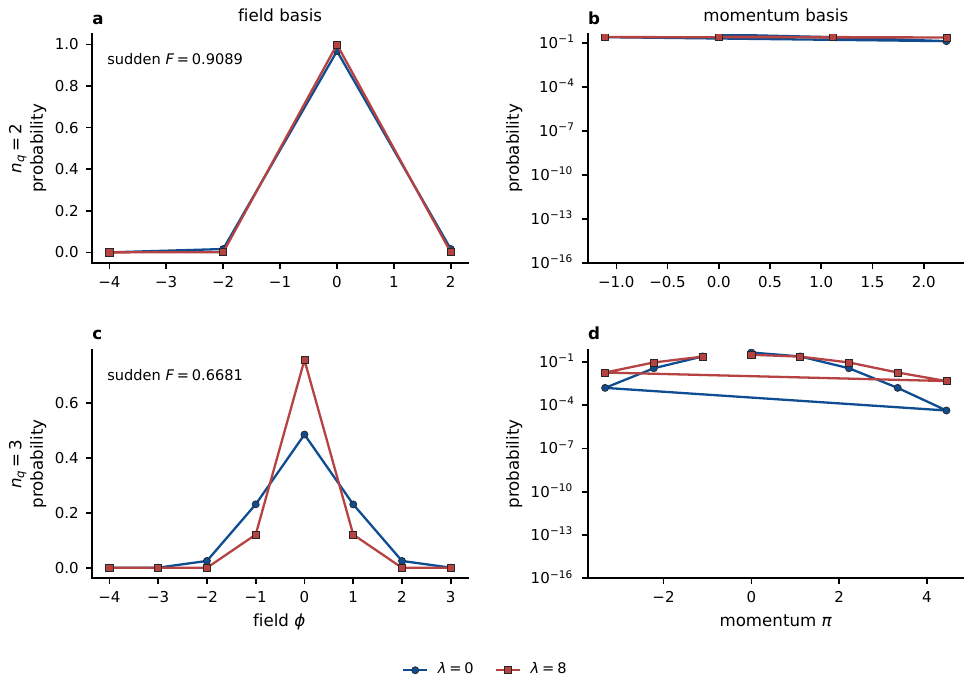}
\caption{\label{fig:si-target-support}
Interaction changes field and momentum support while register resolution changes target distortion (\ev{exact}). Reduced site-zero ground-state probabilities are shown for the four-site chain. Sudden overlaps quantify the distance between free and interacting digitized targets.}
\end{figure}

Figure~\ref{fig:si-target-support} compares exact ground states of the four-site periodic chain at zero and strong coupling. Both register resolutions use the anchor field range. Their sudden overlaps are
\begin{equation}
\left(F_{\nq=2},F_{\nq=3}\right)=\left(0.9088935567,0.6680703165\right).
\end{equation}
Tracing out the other three sites gives the reduced site-zero probabilities shown in both bases. Every reduced density matrix is Hermitian and normalized. The momentum display uses a floor of $10^{-16}$ for numerical zeros.

Interaction narrows the field support and broadens the momentum support. The coarse target remains closer to the free vacuum, consistent with the smaller target distortion used in the adiabatic interpretation. These small registers do not establish a continuum limit.

\section{Seven-model zero-noise extrapolation comparison}
\label{sec:zne_models}

The protected ZNE benchmark uses a periodic linear Klein--Gordon chain with $N=4$ sites at $\nq=2$. Its evolution time is $T=1.0$, and its production count is $r=8$ Strang steps. State preparation is applied once and excluded from folding by barriers. The folded scales are
\begin{equation}
s\in\{1,3,5,7,9\}.
\end{equation}
Each scale uses $4096$ shots. The two depolarizing strengths are $p_2\in\{10^{-3},3\times10^{-3}\}$. The one-qubit strength is $p_1=p_2/10$.

Per-fold simulator seeds are hashed from the base seed $20260717$ and the job tag. Every run records sampled counts and the exact density-matrix probability vector. Shot uncertainties are unbiased empirical standard errors. Compilation uses a fixed transpiler seed at optimization level~1. The fold-three circuit retains $2.99\times$ the fold-one CNOT count.

Seven extrapolants are fitted by weighted least squares without residual rescaling. They comprise the two-fold linear baseline, four all-fold polynomials, and two exponential asymptote models. The fixed exponential asymptote is the observable-grid midpoint $c=-1$. Polynomial uncertainties use exact conditional linear propagation. Exponential uncertainties use a local Jacobian approximation. Decay rates are bounded to $[10^{-6},5]$. Boundary and ill-conditioned solutions are flagged rather than silently regularized.

Every model is also refit to density-matrix expectations at identical nominal precisions. This separates response-shape bias from sampling noise. Uncertainties are cross-checked with $2000$ shared bootstrap resamples. The noiseless reference is never supplied to a fit. Input hashes, source fingerprints, fitted parameters, covariances, and seeds are available in the GitHub repository.

The noiseless Trotter reference is $\langle\phi_0\rangle=0.0893$. The density-matrix linear estimates are $-0.034$ and $-0.411$ at the two noise strengths. Thus additional shots cannot repair the baseline sign error.

The all-fold linear model has $\chi^2/\mathrm{dof}=10.0$ at the lower noise strength. It has $\chi^2/\mathrm{dof}=14.5$ at the higher strength. Held-out residuals reject the two-fold line at $z=2.60$ and $z=3.56$, respectively. The corresponding density-matrix curvatures are $0.177$ and $0.294$. Nonlinearity is therefore present in the deterministic response.

At the higher noise strength, the fixed-asymptote bootstrap spread is $38\times$ the local estimate. The free-asymptote spread is $40\times$ the local estimate. Their respective flagged replicate counts are $52$ and $167$. The quartic fit is interpolating and has condition numbers spanning $25$--$28$. Its nominal consistency at lower noise therefore carries no predictive weight.

Leave-one-out analysis ranks the fixed exponential and quadratic models best on measured folds at lower noise. Their respective RMSE values are $0.029$ and $0.059$. This measures interpolation, not extrapolation accuracy.

The earlier unprotected two-fold study gives a linear estimate of $-0.079$ at the lower noise strength. Its noiseless value is $+0.089$. At the higher noise strength, the estimate is $-0.459$. These values are a separate measurement record from the protected five-fold analysis.

\begin{figure}[t]
\centering
\includegraphics[width=0.98\columnwidth]{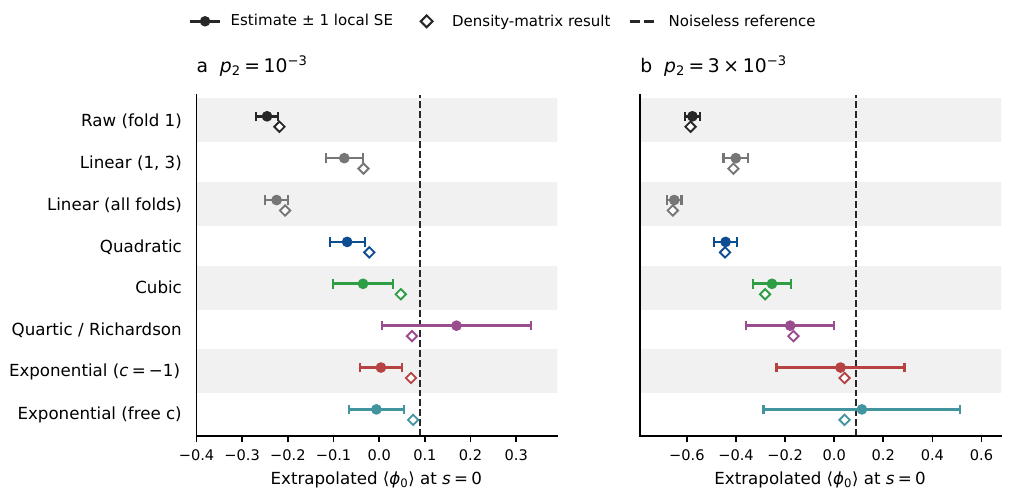}
\caption{\label{fig:zne_estimates}
No tested extrapolant gives a trustworthy correction at both noise strengths (\ev{noisy-sim}). Filled markers show sampled estimates with local uncertainties; open diamonds show density-matrix refits. The dashed line marks the noiseless reference. Bootstrap diagnostics and fit flags are given in Table~\ref{tab:zne_models}.}
\end{figure}

\begin{figure}[t]
\centering
\includegraphics[width=0.98\columnwidth]{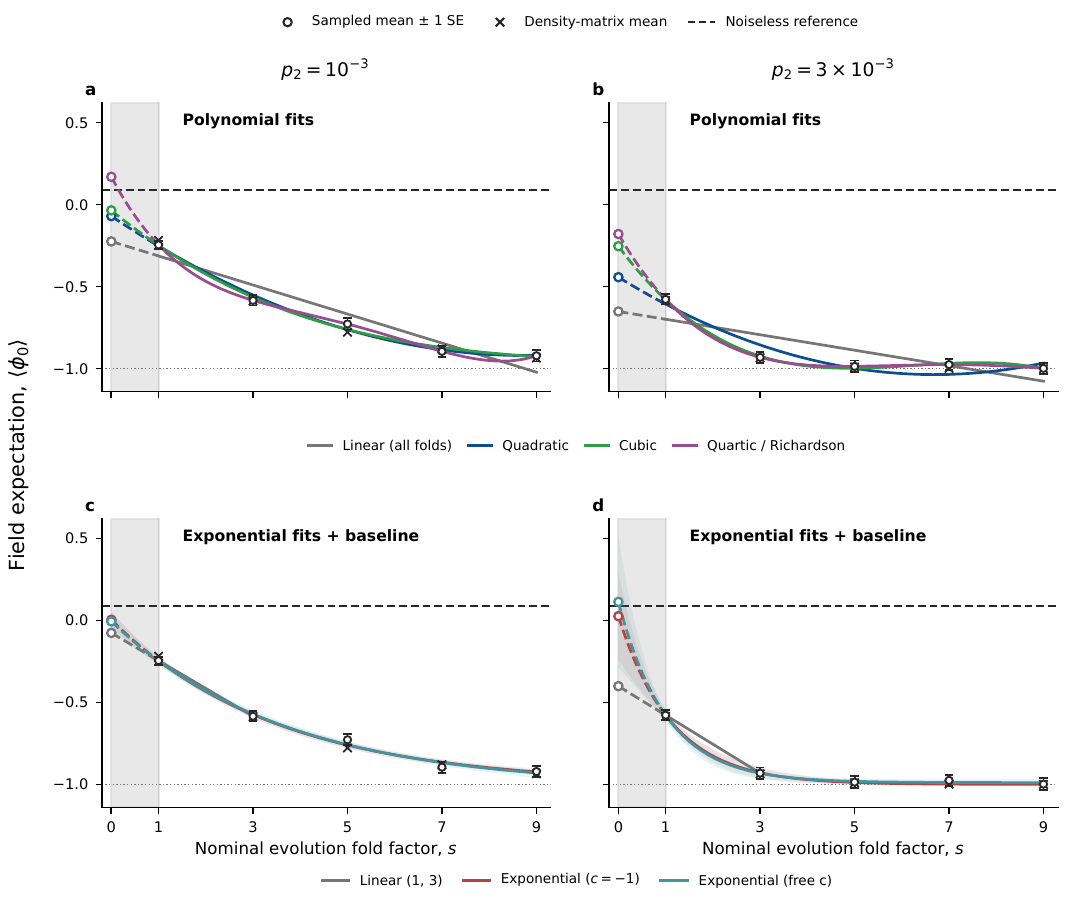}
\caption{\label{fig:zne_summary}
Full response curves expose the nonlinear folded-observable response (\ev{noisy-sim}). Upper panels show polynomial extrapolants; lower panels show exponential models and the linear baseline. Open circles are sampled means, crosses are density-matrix expectations, and dashed lines mark extrapolation regions. Fit diagnostics and uncertainties are recorded in Table~\ref{tab:zne_models}.}
\end{figure}

\begin{table}[t]
\caption{\label{tab:zne_models}
Complete seven-model statistical record (\ev{noisy-sim}). Entries include sampled and density-matrix estimates, propagated and bootstrap uncertainties, goodness-of-fit diagnostics, leave-one-out errors, condition numbers, and flags. Leave-one-out error measures interpolation on measured folds rather than extrapolation accuracy.}
\setlength{\tabcolsep}{3pt}
\scriptsize
\begin{center}
\begin{tabular}{lrrrrrrrrl}
\toprule
model & estimate & SE & boot.\ SE & $\chi^2/\mathrm{dof}$ & $p$ & LOO & cond.\ & DM bias & flags \\
\midrule
\multicolumn{10}{l}{\textbf{$p_2 = 0.001$}}\\[2pt]
Linear (folds 1, 3) & -0.0764 & 0.0403 & 0.0415 & --- & --- & --- & 1.26 & -0.1237 & interpolating \\
Linear & -0.2246 & 0.0248 & 0.0253 & 10 & $1.3\times10^{-6}$ & 0.165 & 1.45 & -0.2954 & --- \\
Quadratic & -0.0702 & 0.0384 & 0.0391 & 1.16 & 0.315 & 0.0589 & 3.34 & -0.1110 & --- \\
Cubic & -0.0354 & 0.0659 & 0.0662 & 1.89 & 0.169 & 0.251 & 8.18 & -0.0420 & --- \\
Quartic / Richardson & +0.1693 & 0.1628 & 0.1710 & --- & --- & --- & 27.8 & -0.0176 & interpolating \\
Exponential (fixed offset) & +0.0039 & 0.0463 & 0.0466 & 0.593 & 0.619 & 0.0291 & 3.78 & -0.0197 & --- \\
Exponential (free offset) & -0.0060 & 0.0600 & 0.0621 & 0.86 & 0.423 & 0.0473 & 10.5 & -0.0150 & --- \\
\midrule
\multicolumn{10}{l}{\textbf{$p_2 = 0.003$}}\\[2pt]
Linear (folds 1, 3) & -0.4009 & 0.0500 & 0.0507 & --- & --- & --- & 1.11 & -0.5000 & interpolating \\
Linear & -0.6516 & 0.0296 & 0.0293 & 14.5 & $1.8\times10^{-9}$ & 0.204 & 1.39 & -0.7469 & --- \\
Quadratic & -0.4424 & 0.0465 & 0.0465 & 4.77 & 0.009 & 0.198 & 3.14 & -0.5338 & --- \\
Cubic & -0.2535 & 0.0774 & 0.0776 & 0.21 & 0.647 & 0.0881 & 7.36 & -0.3708 & --- \\
Quartic / Richardson & -0.1792 & 0.1796 & 0.1841 & --- & --- & --- & 24.8 & -0.2554 & interpolating \\
Exponential (fixed offset) & +0.0257 & 0.2607 & 9.8391 & 0.147 & 0.932 & 0.111 & 6.84 & -0.0473 & --- (52 boot.) \\
Exponential (free offset) & +0.1128 & 0.4008 & 15.9981 & 0.111 & 0.895 & 0.571 & 35.3 & -0.0470 & --- (167 boot.) \\
\bottomrule
\end{tabular}
\end{center}

\end{table}

\section{Duffing-chain convergence audit}
\label{sec:si-duffing}

Table~\ref{tab:duffing} collects worst-case circuit--ED values behind the main convergence diagnostic. The periodic chain has $N=3$ sites and $\mu^2=-0.3$. Its coupling is $\lambda=1.0$, and its production count is $r=16$. The initial state is a displaced product Gaussian. The fidelity target is $0.9$. It is reached only by Trotter refinement at the finest register, not by register refinement at fixed production depth. The fidelity pairs are derived from the same production benchmark states.

\begin{table}[h]
\caption{\label{tab:duffing}
Duffing-chain convergence audit (\ev{noiseless-sim} versus \ev{exact}). Columns give the worst observable deviation and worst state fidelity over the evolution window.}
\footnotesize
\begin{center}
\begin{tabular}{rr|cc}
\toprule
$n_q$ & $r$ & max $|\Delta\langle\phi^2\rangle|$ & min fidelity\\
\midrule
2 & 16 & 1.013 & 0.4043\\
2 & 32 & 0.6184 & 0.6670\\
3 & 16 & 0.3184 & 0.6909\\
4 & 16 & 7.045e-2 & 0.6985\\
4 & 32 & 1.955e-2 & \textbf{0.9026}\\
\bottomrule
\end{tabular}
\end{center}
\end{table}

\begin{figure}[t]
\centering
\includegraphics[width=0.82\columnwidth]{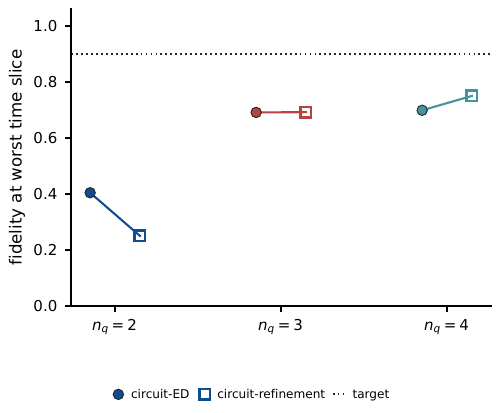}
\caption{\label{fig:si-duffing-pairs}
Fidelity pairs distinguish the digitized-target residual from Trotter refinement (\ev{noiseless-sim} versus \ev{exact}). Filled circles compare the production circuit with exact evolution; open squares compare it with the refined circuit. The dotted guide marks the fidelity target.}
\end{figure}

The circuit--target and circuit--refinement pairs in Figure~\ref{fig:si-duffing-pairs} separate coarse-model distortion from propagation splitting. They preserve the worst-slice values derived from the same production benchmark states.

\section{Additional circuit case-study data}
\label{sec:si-cases}

\subsection{Benchmark checks and sVQA scan}

At acceptance depth $r=1600$, the reproduced Kapil benchmark has maximum deviation $5.45\times10^{-3}$. Its acceptance tolerance is $10^{-2}$. The larger sine-Gordon kink circuit uses $16$ qubits. Its maximum circuit--ED field deviation is $3.651\times10^{-3}$ over all sites and times.

The sVQA scan uses $\nq=2$ and one step $\dd t=0.3$. Its grid is
\begin{equation}
N\in\{4,6,8\},\qquad \lambda\in\{0.5,2,8\}.
\end{equation}
Training uses six states, and testing uses four held-out states. The SPSA budget is $250$ iterations with a fixed seed. Nonlinear share is the nonlinear-kick component of the Strang step infidelity obtained from the exact-linear ablation. A win requires higher held-out accuracy than both Strang and Yoshida propagation.

The Yoshida step is worse than Strang in six of the nine cells at this step size. Intermediate-coupling training infidelity already exceeds the Strang value at the fixed optimizer budget. The depth overhead relative to Strang spans $3.1$--$5.4\%$. At strong coupling, the test-infidelity improvement spans $2.32$--$2.48\times$. Classical training costs range from $7.4$ seconds for the smallest chain to $1664$ seconds for the largest. These costs are not amortized over repeated steps.

\begin{table}[h]
\caption{\label{tab:svqa}
Per-cell held-out sVQA results (\ev{noiseless-sim}). Nonlinear share is obtained from the exact-linear ablation. The depth-ratio column retains all values summarized by the main crossover figure.}
\footnotesize
\begin{center}
\begin{tabular}{rr|rrr|rrc}
\toprule
$N$ & $\lambda$ & S2 & S4 & sVQA & nonlin.\ share & S4/sVQA & verdict\\
\midrule
4 & 0.5 & 4.57e-2 & 8.45e-2 & 3.52e-2 & 56.7\% & 2.85$\times$ & win\\
4 & 2   & 5.95e-2 & 1.27e-1 & 7.47e-2 & 48.2\% & 2.85$\times$ & loss\\
4 & 8   & 1.75e-1 & 1.57e-1 & 7.08e-2 & 67.6\% & 2.85$\times$ & win\\
6 & 0.5 & 7.89e-2 & 1.32e-1 & 5.83e-2 & 61.2\% & 2.89$\times$ & win\\
6 & 2   & 8.88e-2 & 2.14e-1 & 1.07e-1 & 51.7\% & 2.89$\times$ & loss\\
6 & 8   & 2.57e-1 & 2.18e-1 & 1.08e-1 & 69.9\% & 2.89$\times$ & win\\
8 & 0.5 & 9.99e-2 & 1.76e-1 & 7.56e-2 & 60.0\% & 2.91$\times$ & win\\
8 & 2   & 1.14e-1 & 2.57e-1 & 1.39e-1 & 49.2\% & 2.91$\times$ & loss\\
8 & 8   & 3.20e-1 & 2.84e-1 & 1.38e-1 & 70.5\% & 2.91$\times$ & win\\
\bottomrule
\end{tabular}
\end{center}
\end{table}

\subsection{Klein-step incremental comparisons}

The supercritical mass step has height $V_0=4$ on an $N=8$ chain. The original coarse-register nonlinear deviation is $1.012\times10^{-1}$. Matrix-free ED was checked against explicit sparse construction at a smaller benchmark to approximately $10^{-13}$ before production use. At the resolved register, the production nonlinear residual is localized at $t=3.0$. All other production slices are at most $2.6\times10^{-2}$. The full residual is given in the main residual table; Table~\ref{tab:klein-ablation} retains only incremental comparisons.

\begin{table}[h]
\caption{\label{tab:klein-ablation}
Incremental Klein-step error comparisons (\ev{noiseless-sim} versus \ev{exact}). The state-preparation row measures sensitivity of the ED reference itself and cancels in direct circuit--ED comparisons. It is not an additive component of the production residual.}
\footnotesize
\begin{center}
\begin{tabular}{l|l|c}
\toprule
component & comparison & $\max|\Delta T|$\\
\midrule
Trotter & $T_{\rm circ}(r{=}32)-T_{\rm circ}(r{=}64)$ & $7.631\times10^{-2}$\\
Trotter & $T_{\rm circ}(r{=}16)-T_{\rm circ}(r{=}32)$ & $7.571\times10^{-2}$\\
state prep & $T_{\rm ed}({\rm prep.})-T_{\rm ed}({\rm basis})$ & $1.627\times10^{-1}$\\
truncation & $T_{\rm ed}(\nq{=}2)-T_{\rm ed}(\nq{=}3)$ & $5.504\times10^{-2}$\\
\bottomrule
\end{tabular}
\end{center}
\end{table}

\begin{figure}[t]
\centering
\includegraphics[width=0.98\columnwidth]{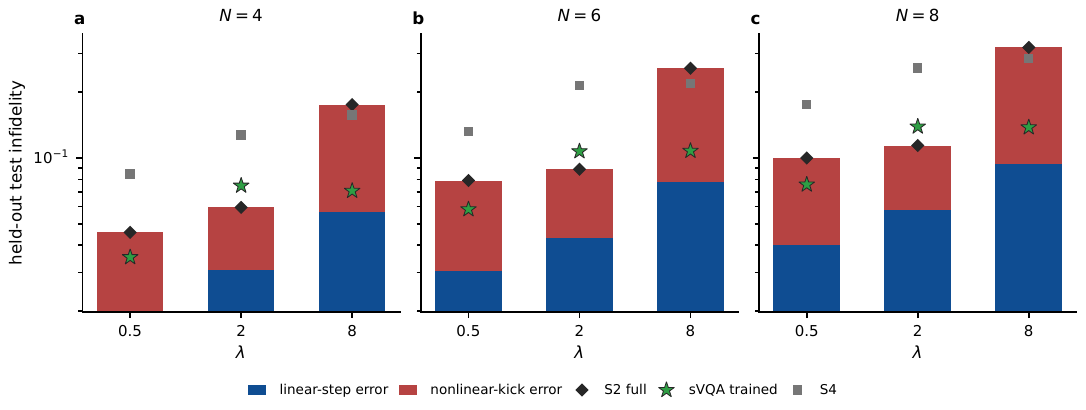}
\caption{\label{fig:svqa_budgets}
The error decomposition explains the observed sVQA crossover (\ev{noiseless-sim}). Panels show the linear-step and nonlinear-kick contributions for each chain size, with full Strang, Yoshida, and trained-sVQA held-out infidelities overlaid. The shared linear error limits what the diagonal trained kick can repair. Numerical values are given in Table~\ref{tab:svqa}.}
\end{figure}

\printbibliography